\documentclass[a4wide]{amsart}

\usepackage{amsmath}  
\usepackage{amsfonts}
\usepackage{times}
\usepackage{helvet}

\usepackage{array}
\usepackage{ragged2e}
\usepackage{relsize}
\usepackage{calc}

\usepackage{graphicx}
\usepackage{color}
\usepackage{mathtools}
\usepackage{bbm}
\usepackage[swedish,english]{babel}

\usepackage[rightcaption]{sidecap}

\usepackage[latin1]{inputenc}
\usepackage[T1]{fontenc}

\usepackage{tikz}
\usetikzlibrary{arrows,decorations.pathmorphing,matrix,chains,positioning}
\usetikzlibrary{calc}

\usepackage{caption}

\newtheorem{theorem}{Theorem}[section]

\newtheorem*{theorem*}{Theorem}
\theoremstyle{remark}

\newcommand{\R}{\mathbb{R}}

\newcommand{\one}{\mathbbm{1} }

\newcommand{\di }{\mathrm{d}}

\newcommand{\scomp}{\mbox{\footnotesize c}}

\title{The BGK equation as the limit of an $N$-particle system}

\begin{document}

\author{Jaewoo Jung  and Bernt Wennberg }

\address{Department of Mathematical Sciences \\ University of
  Gothenburg and Chalmers
  University of Technology \\ SE41296 G\"oteborg \\ Sweden}

\email{zeujung@gmail.com, wennberg@chalmers.se {\textrm(corresponding author)}}

\begin{abstract}
Equations of  BGK-type are derived formally as the limit 
$n\rightarrow\infty$ of the BBGKY hierarchy of a deterministic
particle system of $n$ particles.   
\end{abstract}


\maketitle 

\section{Introduction}
\label{sec:intro}

The BGK equation, 
\begin{align}
  \label{eq:1}
   \frac{\partial f}{\partial t} +
     v\cdot\nabla f -\frac{e \mathbf{E}}{m} \frac{\partial f}{\partial
     v} & = -\frac{\rho}{\sigma} f + \frac{\rho^2}{\sigma} \Phi\,,
\end{align}
was first formulated by  P.L. Bhatnagar, E.P. Gross, and
M. Krook in 1954~\cite{BhatnagarGrossKrook1954} as a model of the
Boltzmann equation. It determines the evolution of the number density
$f=f(x,v,t)$ of charged particles  in phase-space $(x,v)\in \R^3\times\R^3$. 
The left-hand side of the equation corresponds to the collision free
flow of particles, where the electric field $\mathbf{E}$ is computed
from the particle density. The right-hand side is a model of the
collision operator in the kinetic theory of gases, where the constant
$\sigma>0$ controls the collision rate of particles. Because the collision
rate does not depend on the relative velocity of particles, this
corresponds to a gas of so-called Maxwellian molecules.

The most important difference between  kinetic equations like the Boltzmann
equation and the BGK equation is
that the right-hand side of~(\ref{eq:1}) results in the immediate
thermalisation of colliding particles: $\Phi=\Phi_{u,T}$ is the
Maxwellian distribution 
\begin{align}
  \label{eq:2}
  \Phi(x,v,t)= \Phi_{u,T} &= \frac{m}{\left(2\pi k T(x,t)\right)^{3/2}}
      \exp\left(-\frac{m}{2kT(x,t)}\left(v-u(x,t)\right)^2\right)\;,
\end{align}
and   $\rho(x,t)$, $u(x,t)$, and $T(x,t)$ represent the local number
density, mean velocity and temperature
respectively\footnote{In~\cite{BhatnagarGrossKrook1954} the local
  density and velocity are denoted $n$ and $q$}. From here on, we also
assume that units are chosen so that the molecular mass $m$ and
Boltzmann's constant $k$ are set to $1$, and then the local moments are
computed from the density $f$ as   
\begin{align*}
\rho(x,t) &= \int f(v,x,t)\,\di v\,,\nonumber \\
u(x,t) &= \frac{1}{\rho(x,t)} \int v f(v,x,t)\,\di v\,,\\
3 T(x,v) &= \frac{1}{\rho(x,t)}\int (v-u(x,t))^2 f(v,x,t)\di v\,.
                     \nonumber 
\end{align*}
A similar equation was formulated independently by
Welander~\cite{Welander1954}.    

The BGK equation was formulated with the 
purpose of providing a numerically tractable model for a dilute gas,
and is designed to retain the physically most relevant characteristics
of the Boltzmann equation: conservation of mass, momentum and energy,
convergence to a unique equilibrium state, monotonicity of entropy,
etc. Therefore there is no obvious analogy of the BBGKY hierarchy
which connects the Liouville equation for large systems of particles
with the Boltzmann equation. Nevertheless, it is an interesting
question to ask if there is a particle system that yields~(\ref{eq:1})
in analogy with the derivation of the Boltzmann equation.

A partial answer to this question was given
in~\cite{MustafaWennberg2020}, where a spatially homogeneous version
of~(\ref{eq:1}) is derived as the limit of a Markov jump process for
particles, much in the same way as in Kac's derivation of a Boltzmann
equation from a particle system. The particles 
in~\cite{MustafaWennberg2020} can attain two different states, an
active state and a passive state. The collision rate between active
particles is very high, which rapidly pushes the distribution
of active particles towards equilibrium, a Maxwellian. There are no
collisions or interactions between pairs of passive particles, but an
interaction between a passive and active particle which results in a switch
of states. Hence the distribution of passive particles loses particles
from this exchange interaction, and gain particles that are nearly
thermalised from the distribution of active particles. For any fixed
number of particles this is a system for two kinds of particles, but
the limit may be taken such that the fraction of active particles
converges towards zero, effectively yielding only an equation for the
passive particles in the limit.

A different approach which addresses the full BGK equation as in
(\ref{eq:1}), but with no electric field, was presented
in~\cite{ButtaHaurayPulvirenti2021}, and then extended in
\cite{ButtaPulvirenti2023}
and~\cite{ButtaPulvirentiSimonella2023}. The construction consists in
subdividing the physical space in small, similar cells. The particles
then flow across a random number of cells, and when the flow stops all
the particles within a cell collide a large number of times to approach
a local equilibrium before the free flow continues.
The author's prove rigorously that in a
suitable scaling, the one-particle density of the model converges to
the solution of a BGK-equation.

\subsection{A microscopic model}
\label{subsec:microscopic}
We propose a microscopic model that yields a BGK-like
equation in the Boltzmann Grad limit. The underlying idea  is the same
as in~\cite{MustafaWennberg2020}, where the particles exist in two
states, active or passive, which are henceforth called a-particles and
b-particles respectively. The active a-particles collide as in the
usual Boltzmann equation, albeit at a very high rate, but two
b-particles don't interact. A collision between an a-particle and a
b-particle results in an exchange of states, nothing else. It 
is the distribution function for the passive particles that in the
limit will satisfy the a BGK-like equation. But while the model
in~\cite{MustafaWennberg2020} is a random Markov process, we consider
here a system of hard spheres evolving deterministically.

More precisely, we consider a system of $n$ particles, hard spheres,
of radius $r_a$. A particle is fully characterised by its position
$x\in\R^d$ (or a bounded subset of $\R^d$ with suitable boundary
conditions), its velocity $v\in\R^d$ its state $s\in\{a,b\}$ and a
passive-active interaction radius, $r_s$. Two a-particles collide
as elastic hard spheres with radius $r_a$. Two b-particles  do not
interact, but an a-particle and a b-particle interact by the exchange
of state when they come at a distance smaller than $2 r_s$, turning
the a-particle into a b-particle and vice versa. If the
exchange takes place exactly when the particles are at the minimal
distance this evolution is fully reversible, at least except on
a small set of initial data, where three-particle interactions could
pose problems. The following table shows the different interactions:
when they occur, and the outcome of an interaction.

\bigskip

\begin{tabular}{l >{\RaggedRight}p{ 0.18\textwidth}
  >{\RaggedRight}p{0.3\textwidth} %
       >{\RaggedRight}p{0.25\textwidth}}
  Pair & Interaction type & Occurs when & Outcome \\
  \hline\\
  a-a & Hard sphere interaction & $| x_j-x_k | = 2 r_a $ &   $ (v_j',
  v_k') \mapsto (v_j, v_k) $, $(s_j,s_k) =  (a,a)$\\
  a-b & State change interaction &
     $ (x_j-x_k)\cdot (v_j-v_k) = 0$, \;\; $| x_j- x_k | \le 2 r_s $
     &  $ (v_j', v_k') \mapsto (v_j, v_k) $, $(s_j,s_k)\mapsto (s_k,s_j)$\\
  b-b & No interaction
\end{tabular}

\bigskip

The  image below illustrates a normal collision between two active
particles to the left, and an interaction between a passive and an
active particle resulting in a switch of states to the right.

\begin{tikzpicture}[scale=0.7]
  \def\r{1}
  \coordinate (A) at (0,0);
  \coordinate (B) at (45:2);
  \coordinate (D) at (7.5,0.2);
  \coordinate (E) at (7.5,-0.2);
  \coordinate (F) at (12,0.2);
  \coordinate (G) at (12,-0.2);

  \fill[red] (A) circle (\r);
  \fill[red]  (B) circle (\r);
  \fill[blue] (D) circle (\r);
  \fill[red]  (E) circle (\r);
  \fill[red] (F) circle (\r);
  \fill[blue]  (G) circle (\r);

  \draw[line width = 0.5pt] (7.5,-1.7) -- (7.5, 1.7);
  \draw[line width = 0.5pt] (12,-1.7) -- (12, 1.7);
  \draw[->, line width = 1pt] (225:0.2) -- (45:3.5) node[at end, above] {$n_{ji}$};

  \draw[->, line width=1.5pt] (-2,0) -- (A)    node[near start, above] {$v'$};
  \draw[->, line width=1.5pt] (A) -- (0,-2)    node[near end, right] {$v$};
  \draw[->, line width=1.5pt] ($(B)+(2,0)$) -- (B)  node[near start, above] {$w'$};
  \draw[->, line width=1.5pt] (B) --($(B)+(0,2)$)    node[near end, left] {$w$};

    \draw[->, line width=1.5pt] ($(D)+(-2,0)$) -- (D)
    node[near start, above] {$v'$};
  \draw[->, line width=1.5pt] (F) -- ($(F)+(2,0)$)
  node[near end, above] {$v$};
    \draw[->, line width=1.5pt] ($(E)+(2,0)$) -- (E)
    node[near start, above] {$w'$};
  \draw[->, line width=1.5pt] (G) -- ($(G)+(-2,0)$)
  node[near end, above] {$w$};
  
\end{tikzpicture}

\bigskip

An anomalous situation that is not taken into account in the collision
description above is the following, where an allowed configuration with
the overlap of an a-particle and a b-particle turns into a forbidden
configuration when the b-particle has changed state by the
interaction with a second  a-particle: 

\bigskip
{%

\centering
\begin{tikzpicture}[scale=0.7]
  \def\r{1}
  \coordinate (A) at (0,0);
  \coordinate (B) at (0.2,0.7);
  \coordinate (D) at (0.1,2.2);

  \coordinate (E) at (5,0);
  \coordinate (F) at (5.2,0.7);
  \coordinate (G) at (5.3,2.2); 

  \fill[red] (A) circle (\r);
  \fill[blue]  (B) circle (\r);
  \fill[red] (D) circle (\r);
  \fill[red]  (E) circle (\r);
  \fill[red] (F) circle (\r);
  \fill[blue]  (G) circle (\r);

  \draw[line width = 0.5pt] (0.2,-0.1) -- (0.2, 3.3);
  \draw[line width = 0.5pt] (5.2,-0.1) -- (5.2, 3.3);

  \draw[->,line width=1.5pt] ($(D)-(2,0)$) -- (D) node[near start,
  above] {$v'$};
    \draw[->,line width=1.5pt] (G) -- ($(G)+(2,0)$) node[near end,
  above] {$v$};
  
\end{tikzpicture}

}%
\bigskip

\noindent
In the simulations described in  Section~\ref{sec:simulations} this is
handled by 
accepting such overlaps, but only letting collisions take place when
the boundaries of two particles meet externally. This dynamics is not
reversible, but reversibility can be achieved by allowing
an interchange of states between two particles only if it does not
lead to a  forbidden configuration. In the low density
limit this anomalous situation would very rarely occur, and in order
to avoid awkward 
notation in the following we simply neglect the occurrence of these
events. 

The mean free paths for the different interactions are denoted,
$\lambda_{aa}$, $\lambda_{ab}$ (the mean free path for an a-particle
with respect to interactions with b-particles), and
$\lambda_{ba}$. In the Boltzmann grad scaling their orders of magnitude become
\begin{align*}
  \lambda_{aa} \sim \frac{1}{n_a a_a} \qquad  \lambda_{ba} \sim
  \frac{1}{n_a a_s} \qquad  \lambda_{ab} \sim \frac{1}{n_b
  a_s} 
\end{align*}
where $n_a$ and $n_b$ denote the number density of active and passive
particles, and $n=n_a+n_b$ the total number density of particles. And
$a_a$ and $a_s$ denote the $d-1$ dimensional volume of a disk of
radius $r_a$ and $r_s$ respectively (so $a_a=2 r_a$ when $d=2$, and
generally $a_a = v_{d-1}r_a^{d-1}$, where $v_{d-1}$ is the volume of
the unit ball in dimension $d-1$, and similarly for $a_s$ )

The
parameters should be chosen so  that the rate of 
collisions between active particles is sufficiently high to effectively
push them to  equilibrium at all times. This can be expressed as
\begin{align*}
  \gamma = \frac{\lambda_{aa}}{\lambda_{ba}} = \frac{a_s}{a_a} \ll 1 \qquad \mbox{and} \qquad 
   \kappa= \frac{\lambda_{aa}}{\lambda_{ab}} =
  \frac{n_b}{n_a} \frac{a_s}{a_a} \ll 1\,.
\end{align*}
In the second expression, $\kappa$ needs to be small to assure that
the interaction between a-particles and b-particles do not push the
distribution of a-particles away from equilibrium.  Note that this can
be achieved with an arbitrarily small fraction of active particles.

In Section~\ref{sec:bbgky} we show that, formally, and assuming the
propagation of chaos,  taking the limit of the BBGKY
hierarchy with $n_a\rightarrow\infty$, $n_b\rightarrow\infty$ in such
a way that $\gamma = \lambda_{aa}/\lambda_{ba} \rightarrow 0$ yields
the following system of equations for the densities $f_a(x,v,t)$ and
$f_b(x,v,t)$, which are the normalised densities of of a- and b-particles:
\begin{align}
  \partial_t f_a + v\cdot\partial_x f_a
  & = \frac{1}{\lambda_{aa}} Q(f_a,f_a) + \frac{1}{\lambda_{ab}}
    \left( m_1[f_a] f_b - m_1[f_b] f_a   \right) \\
\label{eq:7}
  \partial_t f_b + v\cdot\partial_x f_b
  & =  \frac{1}{\lambda_{ba}}
    \left( m_1[f_b] f_a - m_1[f_a] f_b   \right)
\end{align}
Here $Q(f,f)$ is the usual collision operator in the Boltzmann equation
for hard spheres,  and $m_1[f]$ is the convolution in the velocity
variable of $f$ and the function $v\mapsto |v|$. This is a particular
case of a Boltzmann equation for mixtures, and there is of 
course a huge literature on this topic, at least going back to the
late seventies, with Bobylev's paper~\cite{Bobylev1980} as one
example. A more recently example relevant to the present paper
is~\cite{AmpatzoglouMillerPavlovic2022}, and an example which directly
addresses the BGK equation is~\cite{BisiGroppiMartalo2026}.

If we could prove that a very high collision rate drives $f_a$ towards a
Maxwellian state, also with the influence of the b-particles, then the
equation for the b-particles, Equation~(\ref{eq:7}) is a BGK-like
equation, but with with a velocity dependent collision rate due to the
hard sphere interaction, and where the macroscopic moments that define
the gain term are not directly computed from the solution $f_b$ but
through an Euler system:
\begin{align*}
  \partial_t f_b + v\cdot\partial_x f_b
  & =  \frac{1}{\lambda_{ba}}
    \rho \left( m_1[f_b] \Phi_{u,T} - m_1[\Phi_{u,T}] f_b   \right)
\end{align*}
\begin{align}
  \label{eq:continuity} 
  \partial_t \rho + \nabla\cdot(\rho u) &= 0 \\
  \partial_t (\rho u_j) + \nabla\cdot( \rho u u_j) +
  \partial_{x_j}(\rho T) & = \frac{n_b}{n_a\lambda_{ba}}\rho R_j(u,T,f_b) \nonumber  \\
  \partial_t (\rho( \frac{d}{2} T + \frac{1}{2}u^2)) +
  \nabla\cdot( \rho u ( \frac{d+2}{2}T + \frac{1}{2}u^2))
     &= \frac{n_b}{n_a\lambda_{ba}} \rho R_{d+1}(u,T,f_b)\,. \nonumber
\end{align}
Here $\rho$ $u$, and $T$ are the density, velocity and temperature of the a-particles, written without a subscript $a$.

This system of equations and  the source terms $R_j, j=1...d+1$ are obtained  in
Section~\ref{sec:asymptotics}.  And if $n_a / n_b\rightarrow 0$ in the
limiting process, then the source functions $R_j$ must converge to
zero in the limit, and this determines $T$ and $u$ of the Maxwellian in
the BGK-gain term. The density $\rho$ is then determined by solving
(\ref{eq:continuity}) with the now given velocity field $u=u_a$, and
hence essentially  leaves only a BGK-equation for the $b$-particles.    

\subsection{Motivations from physics}
\label{subsec:physics}

The particle model of this paper was formulated for the purpose stated
in the title, without any particular realistic physical situation in
mind. However, intuitively we thought of the active particles as
charged particles interacting with a repulsive force, and the passive
ones as neutral particles in a gas so dilute that there would be no
collisions, but with the possibility of becoming charged when
interacting with a charged particle. It turns out that similar
situations occur in partially ionised gases, as  discussed {\em
  e.g.} in~\cite{VranjesKonoLuna2016}, in the context of the hydrogen
plasma of the lower solar atmosphere. Their model necessarily
includes the electric field as well as the magnetic field, and the
collision terms include only the charge exchange processes so the
situation is different, but yet related. A similar model is derived
in~\cite{AlharbiSchieskoMinea2023} in a study concerning ion-acoustic
wave instabilities. But in these two examples the ionised gas is
described by a Vlasov-Poisson or Vlasov-Maxwell system, and so there
is no thermalisation that comes from interactions between the charged
particles. There are situations when collisions are important, for
example, in certain regimes of a tokamak plasma~\cite{Dorf_2016},
but we have not found examples that correspond to the particle system
from this paper.

\section{The BBGKY hierarchy}
\label{sec:bbgky}

In this section we present the BBGKY hierarchy related the first of
the models from Section~\ref{sec:intro}, closely following the presentation
in \cite{CercignaniIllnerPulvirenti_book_1994}. The structure is essentially the
same as for a gas of hard spheres, and therefore the Lanford result,
{\em i.e.} short term propagation of chaos, should be possible to
prove in the same way for this model, assuming that $\gamma>0$ and
$\kappa>0$ are fixed. To achieve the goal of the paper, a derivation
of a BGK-equation from a reversible, deterministic particle system we
need to have $\gamma\rightarrow 0$, and hence the Lanford result would
not be sufficient, but the recent results of Deng, Hani and Ma
\cite{deng2025longtimederivationboltzmann,
  deng2025hilbertssixthproblemderivation} could be. Ampatzoglou,
Miller and  Pavlovi\'{c} \cite{AmpatzoglouMillerPavlovic2022} have
proven the (short term) validity of a 
Boltzmann equation for a mixture of hard spheres, and their proof that
the $n$-particle  dynamics is well-defined except for a set if initial
data of measure zero could provide a starting point for proving that
the same holds in the present setting.  We hope to address that
problem in a future paper. 

We start from an $n$-particle distribution where the one-particle
phase space is is
\begin{align*}
  z_j=(x_j,v_j,s_j) \in \Omega\times\R^d\times\{a,b\}\,,
\end{align*}
with  $\Omega\subset\R^d$ together with suitable boundary
conditions.
The full $n$-particle phase space for the system is
\begin{align*}
  \Lambda_n&= \left( \Omega\times\R^d\times\{a,b\}\right)^n
             \setminus \nonumber \\
 &\bigcup_{i,j\le n,i\ne j}\biggl(  \Bigl\{ s_i=s_j=a\;, \; |x_j-x_j|\le r_a
   \Bigr\}\;\;\mathop{\mathlarger{\cup}} \nonumber \\
 & \qquad\qquad\qquad   \Bigl\{s_i\ne s_j\; ,\; (v_i-v_j)\cdot(x_i-x_j) = 0, |x_i-x_j|\le
  r_s   \Bigr\}\biggr) \,.
\end{align*}
For two a-particles, the excluded volume is defined as in the
classical case, whereas the inter\-action between an a-particle and a
b-particle is seen in the exclusion of $d-1$-dimensional disks
orthogonal to $v_i-v_j$. 

Next we define the $n$ particle density $f_n=f_n(z_1,...,z_n,t)$, and
its $k$-particle marginals as
\begin{align*}
  f_{n,k}(z_1,...,z_k,t) = \int \cdots \int f_n(z_1,...,z_n,t)
 \one_{ \Lambda_n} \,
  dz_{k+1}\cdots dz_n.
\end{align*}
Here, as always in this kind of calculations, the functions $f_n$ are
assumed to be symmetric with respect to permutations of the arguments,
and we use 
the short-hand notation
\begin{align*}
  \int g(z)\, dz = \iint \sum_s g(x,v,s)\, dx dv\,,
\end{align*}
where the sum over $s$ means $g(x,v,a)+g(x,v,b)$.

In the absence of external forces acting on the particles the density
$f_n$ satisfies the Liouville equation:
\begin{align*}
  \partial_t f_n + \sum_{j=1}^n v_j \partial_{x_j}f_n  = 0, \qquad
  \mbox{for}\qquad  z= (z_1,...,z_n) \in \Lambda_n\,,
\end{align*}
together with boundary conditions on $\partial \Lambda_n$, which will
be defined shortly. The $k$-particle marginals then satisfy 
\begin{align}
  \label{eq:11}
  0 =& \partial_t f_{n,k} +\sum_{j=1}^n  \int\cdots\int v_j\partial_{x_j} f
       \, \one_{\Lambda_n}\,dz_{k+1}\cdots dz_n  \nonumber \\
     &= \partial_t f_{n,k} + \sum_{j=1}^k v_j \partial_{x_j} f_{n,k} +
       \quad \mbox{boundary terms}\,.
\end{align}
The boundary consists of the boundary of $\Omega$, which we ignore
here, and the boundaries of the excluded sets, as given in the 
definition of $\Lambda_n$ in equation~(\ref{eq:7}).
These excluded sets all are of the form $\{ x_j-x_i  \in A\}$, and
then the argument in~\cite{CercignaniIllnerPulvirenti_book_1994} shows that
equation~(\ref{eq:11}) becomes
\begin{align}
  \label{eq:12}
  \partial_t f_{n,k} & + \sum_{j=1}^k v_j \partial_{x_j}
                       f_{n,k}\nonumber \\
   & =
      \sum_{j=1}^k\sum_{i=k+1}^n\sum_{s_i} \;\;
     \iiint\limits_{\cdots \partial A_{j,i}\cdots}  
  (v_j-v_i)\cdot n_{j,i}  f_n \; 
  dz_{k+1}\cdots   d\sigma_{j,i}(x_i)dv_i \cdots  dz_n\,.
\end{align}
Here the domain of integration,  $\cdots \partial A_{j,i}\cdots $ indicates
that the integral over $x_i$ is to be taken over the boundary
$\partial A_{j,i}$ of the set  $\{ x_j-x_i  \in A\}$,   $d\sigma_{j,i}(x_i)$
is the measure of this boundary, and $n_{j,i}$ is the unit normal pointing
into this excluded set. In the present setting the sets
$A_{j,i}$ are symmetric with respect to reflection in $0\in A$. 

First, when $s_j=s_i=b$, the excluded set is empty because there are
no interactions between two b-particles, and hence the corresponding
terms in the sum are zero.

When $s_j=s_i=a$, the excluded set is a ball, just in the classical
case of hard sphere interactions, and then $\partial A_{j,i}$ is given by
$|x_j-x_i|=2r_a$, and $d\sigma_{j,i}(x_i)$ is the surface measure on this
set and  $n_{j,i}= (x_j-x_i)/(2r_a)$.

In the other case, when $s_j\ne s_i$, the excluded set is a disk.
 Let
$w=w_{j,i}= (v_j-v_i)$, and define the unit disk
\begin{align*}
   D_w= \{ \xi\in\R^{d} \; | \; |\xi|\le 1, \; \xi\cdot w = 0\}\,.
\end{align*}
The boundary $\partial A_{j,i}$ then consists of two copies of $r_s D_w$, with
$n_{j,i}= \pm w/|w|$, and in
equation~(\ref{eq:12}), $f_n$ must be evaluated as the appropriate
limit on this boundary.

The permutation symmetry of $f_n$ implies that all the terms in the
sum over $i$ are the same, as long as $s_i$ is taken into account, and
then  full BBGKY hierarchy becomes
\begin{align*}
  \partial_t f_{n,k} &+ \sum_{j=1}^k v_j\partial_{x_j} f_{n,k} =
                       \nonumber \\
  & \sum_{j=1, s_j=a}^k (n-k) r_a^{d-1}
   \iint_{ S_{j,i}}
   (v_j-v_{k+1})\cdot  n_{j,k+1} f_{n,k+1} \, 
    d\sigma\,dv_{k+1} \nonumber  \\
  & +\sum_{j=1}^k (n-k) r_s^{d-1}
   \iint_{ D_w}|w| 
    \left[f_{n,k+1}(....,x_{k+1},..) \right]_{r_s Dw}
    d\xi\,dv_{k+1}\,.                        
\end{align*}
The arguments of $f_{n,k+1}$ in the two sums in the right-hand side are
\begin{align*}
  f_{n,k+1}(x_1,v_1,s_1,...,x_j,v_j,a, .....,x_j- 2r_a n_{j,i}, v_{k+1},a)\,,
\end{align*}
and 
\begin{align*}
  f_{n,k+1}(x_1,v_1,s_1,...,x_j,v_j,s_j , .....,x_j +r_s \xi , v_{k+1},s_j^{\scomp})\,,
\end{align*}
respectively, where $s^{\scomp}= a$ if $s=b$ and vice versa.
Again, as in \cite{CercignaniIllnerPulvirenti_book_1994}, the integral in the
first sum is split into a part $S_{j,i}^+$ where $ n_{j,i}\cdot
  (v_j-v_i)>0$ and $S_{j,i}^-$. On $S_{j,i}^+$, which corresponds to
  particles in a configuration, leaving a collision, the velocity
  arguments $v_j$ and $v_i$ are changed to the corresponding
  velocities $v_j'$ and $v_i'$ of the particles entering a
  collision. This can be done because the function $f_n$ must be
  continuous along trajectories. Finally the integral over $S_{j,i}^-$
  is changed into an integral over $S_{j,i}^+$ by the change of
  variables $n_{j,i}\mapsto -n_{j,i}$, and hence we define the integral operator
  \begin{align*}
    Q_{k+1}^{r_a} &  f_{n,k+1}( x_1,v_1,s_1, ..., x_k,v_k,s_k)
                    \nonumber \\
    =&   \sum_{j=1, s_j=a}^k
   \int_{\R^d}\int_{S^+} \left| n\cdot (v_j-v_{k+1})\right|
       \\
    &\qquad\qquad\big(f_{n,k+1}(.... x_j,v_j',a, ...., x_j-2r_an,
      v_{k+1}', a) -\nonumber \\
   & \qquad\qquad\qquad   f_{n,k+1}(.... x_j,v_j,a, ...., x_j+2r_an, v_{k+1}, a)
    \big) d\sigma dv_{k+1}  \,. \nonumber
  \end{align*}

The second sum is already more or less written in the desired form,
and explicitly we write
\begin{align*}
  Z_{k+1}^{r_s} &   f_{n,k+1}( x_1,v_1,s_1, ..., x_k,v_k,s_k)
                  \nonumber \\
  =& \sum_{j=1}^k 
   \int_{R^d}\int_{D_{v_j-v_{k+1}}} |v_i-v_{k+1}| \\ 
    &\qquad\qquad\big(f_{n,k+1}(.... x_j,v_j,s_{j}^{\scomp}, ...., x_j+r_s\xi,
      v_{k+1}, s_j) -\nonumber \\
   & \qquad\qquad\qquad   f_{n,k+1}(.... x_j,v_j,s_j, ....,
     x_j+r_s\xi, v_{k+1}, s_j^{\scomp}) 
    \big) d\xi dv_{k+1}  \,. \nonumber
\end{align*}

The Boltzmann hierarchy is obtained by letting $r_a\rightarrow 0 $
and $r_s\rightarrow 0$, while letting the number of particles increase
to infinity in such a way that the limits make sense. For $k=1$ we get
\begin{align}
  \label{eq:27x}
  \partial_t f_{n,1}(x,v,&  a,t) + v\cdot\partial_x f(x,v,a,t) \nonumber\\
   =& (n-1)  r_a^{d-1}
      Q^{r_a}_2 f_{n,2} (x,v,a,t)
                           + (n-1) r_s^{d-1}
   Z^{r_s}_2f_{n,2} (x_1,v_1,a,t)\\
 \partial_t f_{n,1}(x,v,& b,t) + v\cdot\partial_x f(x,v,b,t) \nonumber
  \\
  \label{eq:28x}
    =& (n-1) r_s^{d-1}
       Z_2^{r_s}f_{n,2}(x_1,v_1,b,t) \,.
\end{align}
Because the fraction of a- and b-particles is set and fixed from the
beginning, we may write
\begin{align*}
  f_{n,1}(x,v,s,t) &=  \frac{n_a}{n} f_{a,n,1}(x,v,t)\one_{s=a} +
                   \frac{n_b}{n} f_{b,n,1}(x,v,t) \one_{s=b}
\end{align*}
where $f_{a,n,1}(\cdot,\cdot,t)$ and $f_{b,n,1}(\cdot,\cdot,t)$ are
normalised densities on 
$\Omega\times\R^d$, and similarly
\begin{align*}
  f_{n,2} = &\frac{n_a(n_a-1)}{n(n-1)} f_{aa,n,1}\one_{s_1=s_2=a}
    +\frac{n_a n_b}{n(n-1)} \left( f_{ab,n,1}\one_{s_1=a,s_2=b}
              +f_{ba,n,1} \one_{s_1=b,s_2=a}\right)\nonumber\\
  &+   \frac{n_b(n_b-1)}{n(n-1)} f_{bb,n,1}
   \one_{s_1=s_2=b}\,,
\end{align*}
where now $f_{aa,n,1}$, $f_{ab,n,1}$,$f_{ba,n,1}$, and $f_{bb,n,1}$
for all $t$ are normalised densities on $(\Omega\times\R^d)^2$. The
following 
equations for the a- and b-particle densities are implied by inserting
this into (\ref{eq:27x}) and (\ref{eq:28x}):
\begin{align*}
  \partial_t f_{a,n,1} + v\cdot\partial_x f_{a,n,1}
   &= (n_a-1)  r_a^{d-1}
  Q^{r_a}_2 f_{aa,n,2} + (n_b-1) r_s^{d-1} Z^{r_s}_2f_{ab,n,2}\\
 \partial_t f_{b,n,1} + v\cdot\partial_x f_{b,n,1} 
     & = (n_a-1) r_s^{d-1}
       Z_2^{r_s}f_{ba,n,2} \,.
\end{align*}

We now assume the propagation of chaos, which in our case means that
the limit when  $n\rightarrow\infty$
\begin{align*}
   f_{n,1}(x_1,v_1,s_1,t) \rightarrow f(x_1,v_1,s_1,t)
\end{align*}
exists and that 
\begin{align*}
  \lim_n f_{n,2}(x_1,v_1,s_1,x_2,v_2,x_2,t) =  f(x_1,v_1,s_1,t) f(x_2,v_2,s_2,t)\,,
\end{align*}
and similarly
\begin{align*}
  &f_{a,n,1}(x_1,v_1,t) \rightarrow f_a(x_1,v_1,t) \\
  &f_{aa,n,2}(x_1,v_1,x_2,v_2,t) \rightarrow f_a(x_1,v_1,t)f_a(x_2,v_2,t)
\end{align*}
as well as the corresponding limits for the other related densities. 
The limit is taken as $n=n_a+n_b$, and $n_a\rightarrow\infty$
and $n_b\rightarrow\infty$, and  then, at least formally,
\begin{align*}
   Q^{r_a}_2 f_{aa,n,2} (x,v,t) \rightarrow Q(f_a,f_a)(x,v,t)\,,
\end{align*}
where Q is the usual collision operator in the Boltzmann equation for
hard spheres:
\begin{align*}
  Q(f_a,f_a)(x,v,t) = \int_{R^d}\int_{S^{d-1}}
  \big( &f_a(x,v',t) f_a(x,v_*',t)- \nonumber\\
  & f_a(x,v,t) f_a(x,v_*,t)\big)
  |(v-v_*)\cdot \omega| \, d\omega dv_*\,.
\end{align*}
The formal limit of the state change operator is obtained similarly:
\begin{align*}
   Z_{2}^{r_s} &   f_{ab,n,2}( x,v,t)
      \rightarrow \nonumber \\
  &\int_{R^d} |v-v_*| \big(f_{b}(x,v,t)f_a(x,v_*,t) -
    f_{a}(x,v,t)f_{b}(x,v_*,t)   \big) dv_* \\
 & = f_{b}(x,v,t) m_1[f_a](x,v,t) -
   f_a(x,v,t) m_1[f_{b}](x,v,t) \nonumber
\end{align*}
 and where
\begin{align*}
  m_1[f](x,v,t) = \int_{\R^d} |v-v_*| f(x,v_*,t)\,dv_*\,;
\end{align*}
this holds also after interchanging a and b.

Summarising these steps results in 

\begin{align}
  \label{eq:27}
  \partial_t f_a & + v\cdot f_a  = \frac{1}{\lambda_{aa}}Q(f_a,f_a) + \frac{1}{\lambda_{ab}}
  \left(  m_1[f_a] f_b  - m_1[f_b]  f_a\right)
\end{align}
and
\begin{align}
  \label{eq:28}
  \partial_t f_b & + v\cdot f_b  =\frac{1}{\lambda_{ba}}\left( m_1[f_b] f_a  -
 m_1[f_a]  f_b \right)   
\end{align}

Because our aim is to derive a BGK-like equation in the limit, it is
natural to set  $\lambda_{ba} = 1$, which we will have $r_s^{d-1} \sim
n_a^{-1}$, and hence that $\lambda_{ab}\sim n_a / n_b$. 

\section{Macroscopic moments and asymptotic models}
\label{sec:asymptotics}

Taking $\lambda_{aa}\rightarrow 0$ in equation~(\ref{eq:27}) forces
$f_a$ close to a Maxwellian, and we proceed here, still only formally,
with a Hilbert expansion of $f_a$
(see~\cite{CercignaniIllnerPulvirenti_book_1994}). To this end we make the
ansatz $f_a = f_0 
+ \lambda f_1 + \lambda^2 f_2 ...$, where $\lambda$ is written without
the subscript $aa$. From the lowest order terms we find that $f_0= \rho
\Phi(u,T)$ (see equation~(\ref{eq:2}) ), where $\rho=\rho_a(x,t)$, $u(x,t)$
and $T(x,t)$ are the local density, mean velocity and temperature
respectively. In appropriate units, we may set the Boltzmann constant
$k=1$ and molecular mass $m=1$. The following terms in the expansion,
corresponding to $\lambda^{0}$ are
\begin{align}
  \label{eq:29}
  \partial_t f_1 + v\cdot\nabla f_1 & = Q(f_0,f_1) + Q(f_1, f_0) +
   \frac{n_b}{n_a}\left( m_1[f_0] f_b - m_1[f_b] f_0 \right)\,. 
\end{align}
The null-space of the linear operator $ f_1\mapsto  Q(f_0,f_1) +
Q(f_1,f_0) $ is  spanned by the functions  $1, v_j, |v|^2$, and
multiplying equation~(\ref{eq:29}) with these functions and
integrating over $v$ yields the compressible Euler equations for
$\rho(x,t)$, $u(x,t)$ and $T(x,t)$, but with additional source terms $R_j$
coming from the coupling with the equation for the b-particles:
\begin{align}
  \partial_t \rho_a + \nabla\cdot ( \rho_a  u ) &= \rho_a \frac{n_b}{n_a}
                                              R_0\label{eq:30} \\ 
  \partial_t (\rho_a u_j) + \nabla\cdot( \rho_a u u_j ) + \partial_{x_j}
  (\rho T) &=  \frac{n_b}{n_a}  \rho_a R_j \label{eq:30ii}\\
  \partial_t\big(\rho_a (\frac{d}{2}T + \frac{1}{2}u^2 ) \big) +
  \nabla\cdot\big(\rho_a u (\frac{d+2}{2}T + \frac{1}{2}u^2) \big)
    &= \frac{n_b}{n_a} \rho_a  R_{d+1} \label{eq:30iii}
\end{align}
The source terms are of the form
\begin{align*}
 R_j = R_j(u,T,f_b)  =   & \frac{1}{\rho_a}\int \left( m_1[f_0](v)  f_b(v)
                                      - m_1[f_b](v) 
                    f_0(v) \right) \varphi_j(v) \, dv  \nonumber \\
  &=   \frac{1}{\rho_a} \iint |v-v_*| \left( f_0(v_*)  f_b(v)  -
    f_b(v_*) f_0(v) 
    \right) \varphi_j(v)\,dvdv_* \nonumber \\
  &=  \iint |v-v_*| \Phi_{u,T}(v_*) f_b(v) \left(
    \varphi_j(v)-\varphi_j(v_*)\right) \,dv dv_*\,,
\end{align*}
where  $\varphi_0(v)=1$, $\varphi_j(v) = v_j$ ($j=1,...,d$), and
$\varphi_{d+1}(v) = |v|^2/2$. Obviously $R_0=0$,  which is expected since
the number of a and b-particles are preserved in all interactions.

Clearly,  the limits, if any, depend on the ratio $n_b/n_a$ when $n_a$ and
$n_b$ converge to infinity. If $n_b/n_a\rightarrow 0$, then the flow
of the a-particles will be fully described by the Euler equations, and
Equation~(\ref{eq:28}) is similar to a linear Boltzmann  equation with
a time and space dependent collision term. Of course, the collision
term corresponds to the particular molecular interaction of a- and 
b-particles. When $n_b/n_a$ converges to a
finite limit the Euler equations with source terms and the linear
Boltzmann equation remain coupled in the limit.

For the purpose this paper the most interesting case is when 
the limit is taken so that the ratio $n_b/n_a\rightarrow\infty$. If
the limit is to exist, with uniform bounds of the moments $\rho_a$,$u$
and $T$ and their derivatives,  we must have, if $\rho_a>0$, 
\begin{align}
  \label{eq:34}
  \iint |v-v_*| \left(\phi_j(v)-\phi_j(v_*)\right) \Phi_{u,T}(v_*) 
    f_b(v)\,dv_* dv = 0  \\
   j=1...,d+1\,.\nonumber
\end{align}
a system of $d+1$ equations for the moments  $u_1,...,u_d$ and $T$,
which depend on $x$ and $t$ through $f_b$ only. We prove in
Section~\ref{sec:parameter_equation} that these equations have a
unique solution with 
$T\ge 0$, at least if $f_b$ has three bounded moments, and then 
this fully determines the right hand side of equation~(\ref{eq:28})
for the passive particles, 
without the need for solving the Euler equations for active
particles. The result is  
\begin{align}
  \label{eq:35}
    \partial_t f_b & + v\cdot \nabla f_b  =  \rho_a \bigg(
                     m_1[f_b] \Phi_{u,T}  - 
 m_1[\Phi_{u,T}]  f_b \bigg)  
\end{align}
which may be considered as a hard-sphere version of the BGK
equation, except that the density of the a-particles is still present
through 
$\rho_a$. In this case the Euler equations reduce to just $\partial_t
\rho_a + \nabla\cdot(\rho_a u) = 0\;\;$,
{\em i.e.},  the a-particles are simply convected along with the flow
determined by Equation~(\ref{eq:34})\,.

However, this assumes that the left-hand side remains uniformly
  bounded in the limit, and this is a very strong assumption that is
  likely to fail near the boundaries, if any. Boundary layers appear
  already when deriving fluid equations from the usual Boltzmann
  equation, and taking the limit $n_b/n_a\rightarrow\infty$ in the
  equations (\ref{eq:30ii}) and  (\ref{eq:30ii}) close the boundaries
  requires a more detailed analysis than what is carried out here. A
  sequel to this paper will deal with this, and provide further
  numerical simulations.      
  The boundary effects can be clearly seen in the simulations below.

Alternatively it is possible to make $\lambda_{aa}\rightarrow 0$ and
$n_a/n_b\rightarrow 0$ simultaneously. For example, if we fix
$\lambda_{ba}$ (which should remain constant in the limit), and
$\epsilon$, and set
\begin{align*}
  n_a = (\lambda_{ba}\epsilon^3)^{-1} ,\qquad \qquad
  & n_b =\epsilon^{-4} \\
  a_a = \epsilon \lambda_{ba},\qquad \qquad
  & a_s = \epsilon^3
\end{align*}
we find that $\lambda_{aa}\sim \epsilon^2$, and $\lambda_{ab}\sim
\epsilon $. Expanding $f_a = f_0 + \epsilon f_1 + \epsilon^2 f_2 ...$
and inserting this into (\ref{eq:27}) gives the following
  expressions for the first order of  $\epsilon$
  \begin{align}
    \epsilon^{-2}:&   \qquad Q(f_0,f_0) \; = \; 0 \\
    \epsilon^{-1}:&   \qquad Q(f_0,f_1) + Q(f_1,f_0) + m_1[f_0]f_b -
                    m_1[f_b]f_0 \;=\;0\\
    \epsilon^0:&      \qquad Q(f_0,f_2) +2 Q(f_1,f_1) + Q(f_2,f_0) +
                 m_1[f_1]f_b -m_1[f_b]f_1  \; = \nonumber \\
               &
                 \qquad\qquad\qquad\qquad\qquad\qquad\qquad\qquad\qquad\qquad\qquad\qquad \partial_t f_0 + v\cdot \nabla f_0 \label{eq:x46}
  \end{align}
Now the equations (\ref{eq:34}) appear as the solvability conditions
for the term of order $\epsilon^{-1}$, and the equation for $\rho$,
$\partial_t \rho + \nabla\cdot(\rho u) =0$, comes from integrating
(\ref{eq:x46}) over  $v$.
  
Equation (\ref{eq:35})  is similar to BGK-models with velocity dependent
collision frequency that are derived an analysed in
e.g.~\cite{ZhengStructrup2005} or~\cite{HaackEtal2021}, but with a
different means of obtaining the parameters of the
Maxwellian.

\section{A remark on Maxwellian interactions}

If the interaction between a- and b-particles are modified by
rescaling the disk of interaction, so that the exchange of state takes
place on the disks  $\{  (v_j-v_i)\cdot (x_j-x_i) = 0 , \; |x_j-x_i|\le
  2 r_s |v_j-v_i|^{-1/(d-1)}\}$, the factor $|v_,-v_i|$ in the state
  change operator is cancelled, and the result is a Maxwellian type of
  interaction. This is a long range interaction, and the particle
  system is much more difficult to study, theoretically as well as
  numerically, although this particular kind of interaction with an
  instantaneous jump on the line orthogonal to $v-v_*$ may be easier
  to treat than a long range interaction resulting from an inverse
  power law. The resulting kinetic equations are simplified,
  because now the source terms are just

  \begin{align*}
  R_j(u,T,f_b)
  &= \iint  \left(\phi_j(v)-\phi_j(v_*)\right) \Phi_{u,T}(v_*) 
    f_b(v)\,dv_* dv = 0  \\
  &\hfill\phi_j=1,v_1,...,v_d, |v|^2\,.\nonumber
\end{align*}
and therefore the parameters of the Maxwellian in the collision term
are just the first moments of the solution $f_b$. If in addition the
initial data are prepared so that $\rho_a /\rho_b$, the quotient of the
density of a- and b-particles, is constant throughout the domain
$\Omega$, then it will remain constant over time, because the two kinds
of particles are convected with the same velocity $u$. In this way we
effectively recover the original BGK equation, however, without the
electric field.

\section{ Equations for the parameters in the gain term Maxwellian }

\label{sec:parameter_equation}

The parameters $u$ and $T$ for the Maxwellian $\Phi_{u,T}$ are
determined by the equations $R_i(u,T) = 0$, for $i=1,...,d+1$, where
\begin{align}
  \label{eq:37}
  R_i(u,T,f_b) &= \iint |v-v_*| (v_i-v_{*i}) \frac{1}{(2\pi
                 T)^{d/2}}e^{-\frac{1}{2T}|v-u|^2} f_b(v_*)\,dvdv_* \\
  &\leavevmode\hphantom{\iint |v-v_*| (v_i-v_{*i}) \frac{1}{(2\pi
                 T)^{d/2}}e^{-\frac{1}{2T}|v-u|^2} f_b(v_*) }
    i=1,...,d \nonumber  \\ 
  \label{eq:38}
  R_{d+1}(u,T,f_b) &= \iint |v-v_*| (|v|^2-|v_{*}|^2) \frac{1}{(2\pi
  T)^{d/2}}e^{-\frac{1}{2T}|v-u|^2} f_b(v_*)\,dvdv_*
\end{align}

Because $f_b$ depends on the spatial variable $x$ and on time $t$,
these appear as parameters in the equations. It is not very difficult
to establish first that for any $T\ge 0$, the 
set of equations $R_i(u,T)=0,\; i=1,...,d$ have unique solution $u(T)$. This gives
a scalar equation $R_{d+1}(u(T),T) = 0$, and again it is not difficult
to prove that this equation has a solution: one shows the function
$R_{d+1}(u(T),T)$ is a continuous function of $T$, $u_{d+1}(u(0),0)
  \le 0$ and  $u_{d+1}(u(T),T)\rightarrow \infty$ when
  $T\rightarrow\infty$, and so there must be a solution for some
  $T$. It seems much more difficult to prove uniqueness by directly
  looking at the equations. However, there is a nice variational
  formulation that gives existence and uniqueness at the same
  time\footnote{This formulation was suggested by ChatGPT when we
    asked for references concerning the set of equations. Therefore it
    is probably present in literature in some form, but we have not
    found  any other references than those listed at the end of the paper.}.
 We first set $s=\sqrt{T}$ and make a change of variables in the
 expressions in the equations~(\ref{eq:37}) and (\ref{eq:38}):
 \begin{align}
   \label{eq:39}
   0 &= \iint |s v + u -v_*|^p (s v_i + u_i -v_{*i}) \frac{1}{(2\pi
       )^{d/2}}e^{-\frac{1}{2}|v|^2} f_b(v_*)\,dvdv_* \\
    &\leavevmode\hphantom{\iint |v-v_*| (v_i-v_{*i}) \frac{1}{(2\pi
                 T)^{d/2}}e^{-\frac{1}{2T}|v-u|^2} f_b(v_*) } \qquad
      i=1,...,d
      \nonumber
   \\
  \label{eq:40}
  0  &= \iint |s v + u -v_*|^p (|s v + u|^2-|v_*|^2) \frac{1}{(2\pi
  )^{d/2}}e^{-\frac{1}{2}|v|^2} f_b(v_*)\,dvdv_*\,.
\end{align}
These equations are slightly generalised by adding the power $p$ to the
factors $|s v + u -v_*|$. Values of $p$ other than 1 would correspond
to the so-called variable hard spheres models that have appeared in
literature.

\begin{theorem}
  Let
  \begin{align}
    \label{eq:41}
    \Psi(s,u)
      &=
      \iint  \left( \frac{ |s v + u -v_*|^{2}}{s}\right)^{-(2+p)/2}
        \frac{1}{(2\pi)^{d/2}}e^{-\frac{1}{2}|v|^2}
        f_b(v_*)\,dvdv_*\,. 
  \end{align}
  Assume that $0\le p \le 1$ and that  $f_b$ has $p+2$ bounded
  moments, so that the integral in 
  Equation~(\ref{eq:41}) is well defined.  
  The stationary points of $\Psi$ are given by the equations
  (\ref{eq:39}) and (\ref{eq:40}). The function $\Psi$ is jointly
  convex in the variables $s\ge 0$ and $u\in\R^d$ and therefore has a 
  unique stationary point. This  implies existence and uniqueness
  of a solution to the system (\ref{eq:39}) and (\ref{eq:40}).
\end{theorem}

\begin{proof}
  Under the given conditions it is allowed to differentiate under the
  integral sign, and because
  \begin{align*}
    \frac{\partial}{\partial u_i} |s v + u -v_*|^{2+p}
       &= (2+p) |s v + u -v_*|^p (s v_i + u_i -v_{*i})
  \end{align*}
  equation~(\ref{eq:39}) is equivalent to $\frac{\partial}{\partial
    u_i} \Psi(s,u)=0$, at least when $s>0$. Next,
  \begin{align}
    \frac{\partial}{\partial s} &
      \left( s^{-q} |s v + u -v_*|^{2+p}\right)\nonumber\\ 
    &= -q s^{-q-1} |s v + u -v_*|^{2+p} +  s^{-q}(2+p) |s v + u
      -v_*|^{p}v\cdot(s v + u- v_*) \nonumber \\
    &= s^{-q-1}  |s v + u -v_*|^{p} \left( (2+p) s v\cdot(s v + u-
      v_*) - q  |s v + u -v_*|^{2}\right) \label{eq:43}\,,
  \end{align}
  and the parenthesis to the right can be written
  \begin{align*}
    ( 2+p) & s v\cdot(s v + u-
    v_*) - q  |s v + u -v_*|^{2} \nonumber \\
    &= (2+p) (sv +u)\cdot (sv +u -v_*) -  (2+p) u \cdot (sv +u -v_*) \\
   &  \qquad\qquad\qquad   - q |sv +u|^2 + 2q (sv + u)\cdot v_* - q |v_*|^2
     \nonumber \\
           &= (2+p-q) |s v + u - v_*|^2 - q |v_*|^2 \\
     & \qquad \qquad - (2+p- 2q )(s v +u)\cdot
      v_*  -  (2+p) u \cdot (sv +u -v_*) 
  \end{align*}
  Setting $q = (2+p)/2$ gives
  \begin{align}
    \label{eq:44}
    \frac{2+p}{2}\left( |s v + u|^2-|v_*|^2\right) + (2+p) u\cdot(sv -u -v_*)\,,
  \end{align}
and inserting this expression first into (\ref{eq:43}), multiplying by
$(2\pi)^{-d/2} \exp(-|v|^2) f_b(v_*)$ and integrating gives exactly
the expression (\ref{eq:40}) multiplied by $(2+p) s^{-(4+p)/2}$
plus a term coming from $ (2+p) u\cdot(sv -u -v_*)$ in (\ref{eq:44}),
but this term vanishes for any solution that
satisfies~(\ref{eq:39}).

This completes the proof that the stationary points of the function
$\Psi(s,u)$ are given by solutions of the system
(\ref{eq:39}) (\ref{eq:40}). It remains to prove that $\Psi(s,u)$  is a convex
function, jointly in $u$ and $s$, and that follows from the fact that
for all $v, v_*$ the function 
\begin{align*}
 \left(\frac{|s v + u -
  v_*|^2}{s}\right)^{1+p/2} 
\end{align*}
is convex: the function  $r \mapsto r^{1+p/2}$ is increasing and strictly convex
for $r>0$, and
\begin{align}
  \label{eq:46}
  \frac{|s v + u -
  v_*|^2}{s} = s |v|^2 + v \cdot ( u-v_*) + \frac{|u-v_*|^2}{s}
\end{align}
is convex in $(s,u_1,...,u_d)$ (only the last term is not immediately
obvious). Let $H\in \R^{d+1}$ be the Hessian of the expression 
in~(\ref{eq:46}). It is easy to see that for given $x\in\R^{d+1}$ we
have $x^t H x >0$ outside a set of $v, v_*$ of measure zero, and hence
the Hessian $H_{\Psi}$ of $\Psi$ is strictly positive definite.
Therefore  $\Psi$ a strictly convex function
with a unique stationary point. This concludes the proof.
\end{proof}
  
\section{ Simulation results }
\label{sec:simulations}
The simulations presented here are made as an illustration of the
model for the  BGK-equation. We consider a system of $n_a$ a-particles
and $n_b$ particles in two spatial variables that interact as
described in Section~\ref{subsec:microscopic}. The simulations are
performed as exact (to double precision) molecular dynamics  in
a domain $(x_1,x_2) \in \Omega = \left\{ (x_1,x_2) \,
  -1<x_j<1 \right.$,  $\left. j=1,2 \right\}$ with 
periodic boundary conditions in the $x_1$-direction. The active
a-particles are specularly reflected on $x_2 = \pm 1.0$, whereas the
b-particles satisfy diffuse boundary conditions with different
tangential velocities (to be compared with a Couette flow). To
initialise the 
simulation, the time for the future time for all interactions between
pairs of particles, as well as
all interactions with boundaries, are computed and these events are
scheduled in a priority queue. The events are then performed, one by
one, updating the queue accordingly. And to keep the computations
more efficient the domain $\Omega$ is subdivided into a large number
of subdomains, and then the scheduled events also include the times
when a particle leaves one subdomain and enters another. The
computational overhead for this is considerable, but it scales so well
with the number of particles that it can be run with rather large
values of $n_a$ and $n_b$.

We have run the particle system so as
to achieve a stationary state, and we compare results with a numerical
solution of the BGK-model ( equation (\ref{eq:35}) together with the
Euler system for a stationary Couette flow in a slab) where the parameters
have been chosen so as to give the same mean free path.

\begin{SCfigure}[1.0][htbp]          
\centering
  \includegraphics[width=0.7\textwidth]{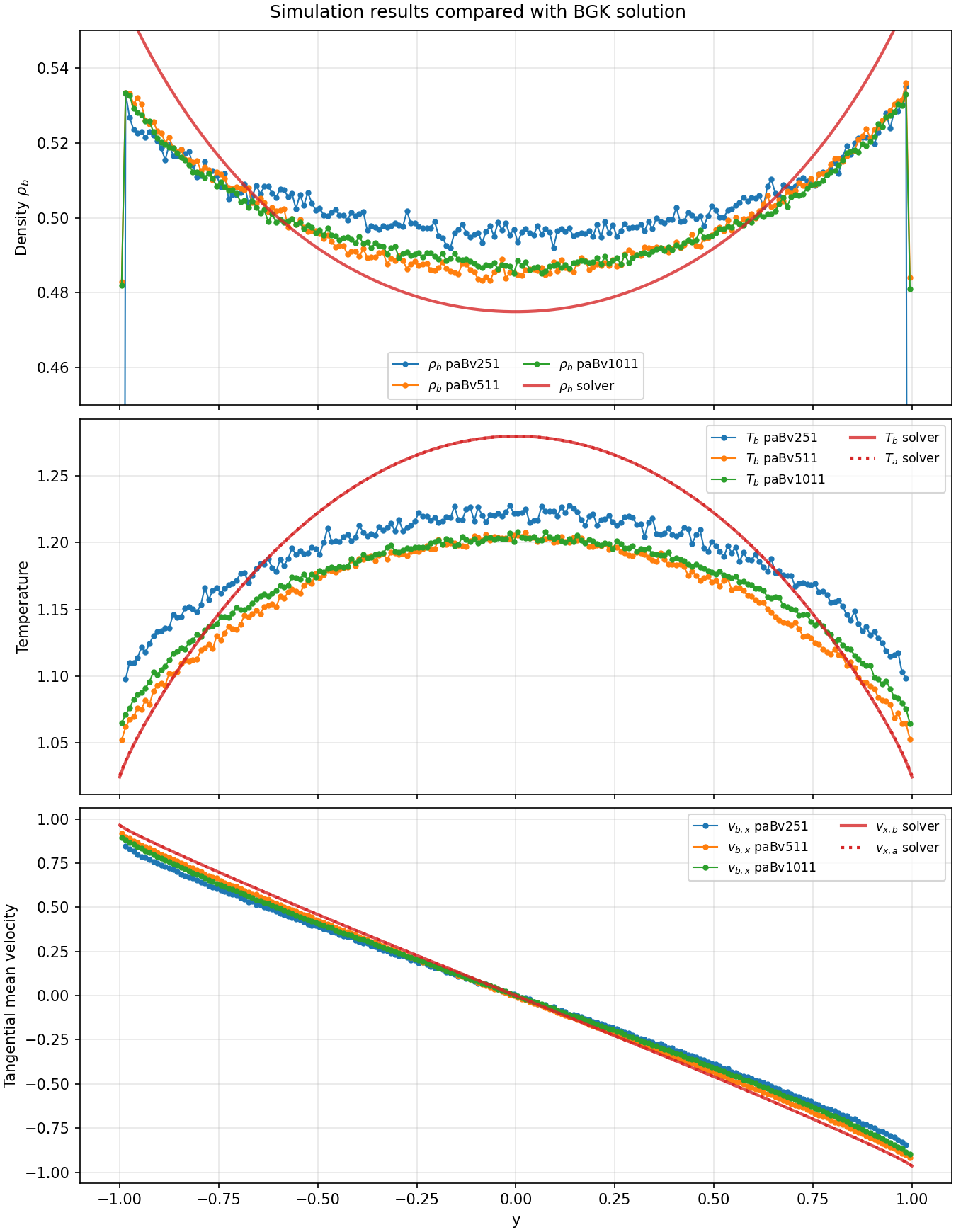}
  \caption{\raggedright This graph shows statistics of the b-particles
    from three different particle simulations, and compares these results with a
    solution from the BGK-solver. The parameters for the three
    simulations, denoted paBv251, paBv511 and paBv1011 are given in
    Table~\ref{tab:simpars}. The simulation results from the particle
    system and the result of the BGK-solver are qualitatively similar,
  but are yet quite different, with a much flatter density and temperature
  profile for the particle simulations.}
 \label{fig:fig6}
\end{SCfigure}

The result is shown in  Figure~\ref{fig:fig6} where statistics from
three different particle simulations are plotted together with the
numerical solution of the BGK-system. The particle simulations show
the same qualitative behaviour as the BGK-system, but the differences
are considerable. Of course, the 
parameters used in the particle simulation, {\em i.e.} the number of
particles and their interaction radii, are very far from the limit
$\lambda_{aa}\rightarrow 0$ and $n_b / n_a\rightarrow \infty$, but it
may also be related to the comment above, that the derivation of the
BGK-system requires a more precise analysis of boundary layers. This
will be the topic of a sequel to the present paper.

\begin{SCfigure}[1.0][htbp]          
\centering
  \includegraphics[width=0.7\textwidth]{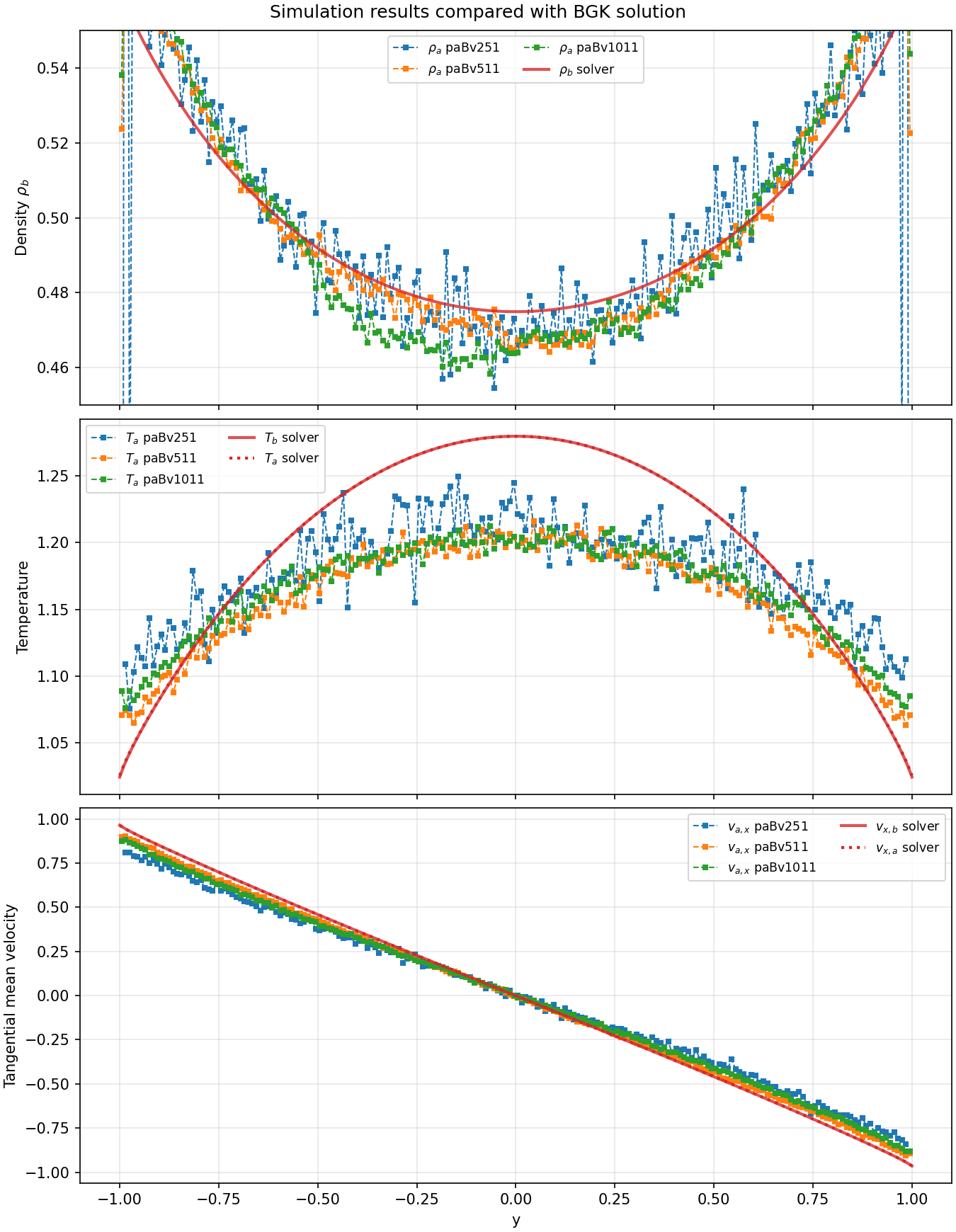}
  \caption{\raggedright This graph shows statistics of the a-particles
    of from the same simulations as those presented in Fig~\ref{fig:fig6}.}
 \label{fig:fig7}
\end{SCfigure}

\begin{SCfigure}[1.0][htbp]          
\centering
  \includegraphics[width=0.7\textwidth]{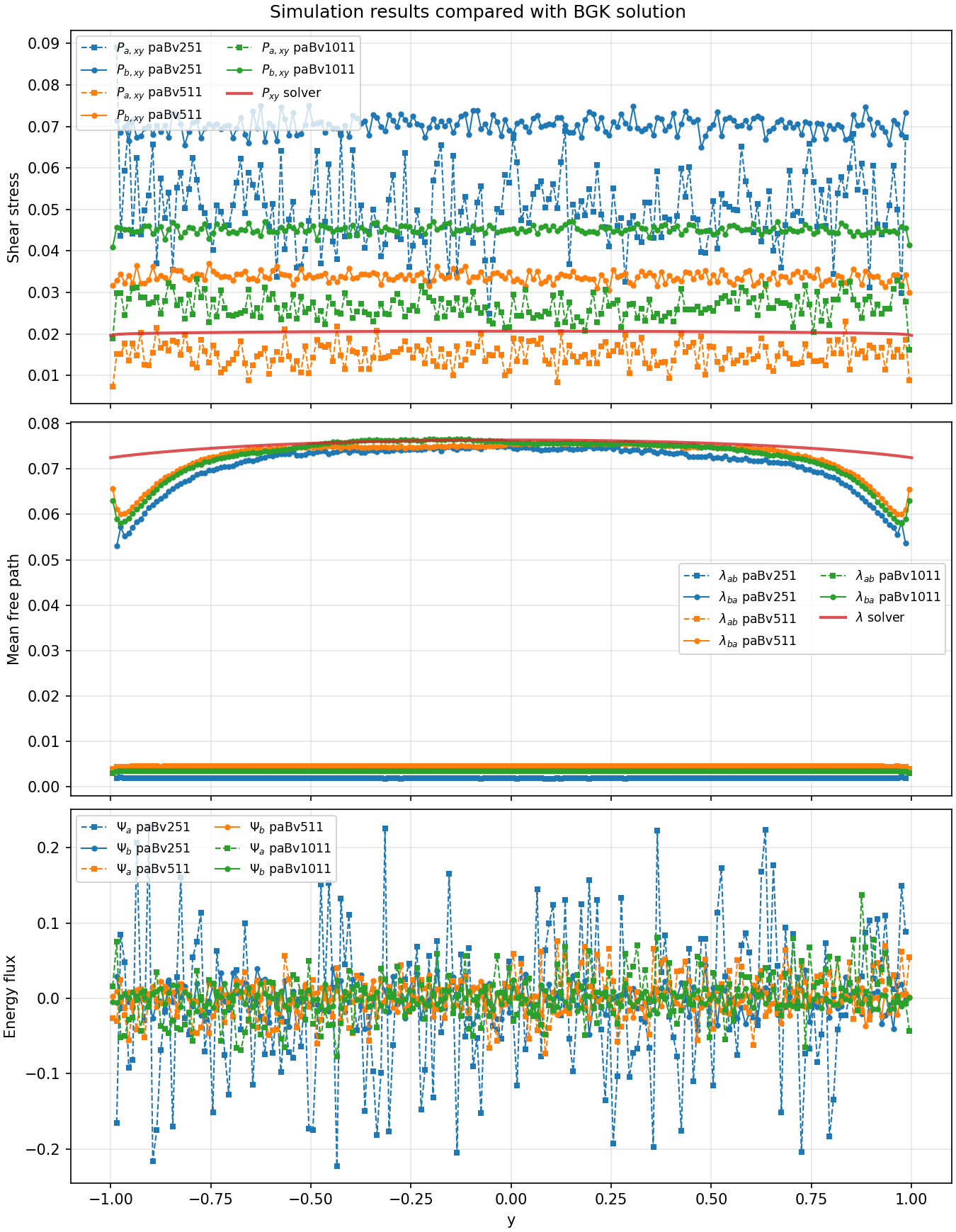}
  \caption{\raggedright This graph compares shear stress, mean free
    path and energy flux for the a and b-particles from the different
    simulations with the corresponding values computed from the BGK
    solution. The mean free paths for the particle simulations are
    computed from the average of distances that a particle moves
    between two collisions. Note that these are smaller than the
    values in Table~\ref{tab:simpars}}
 \label{fig:fig8}
\end{SCfigure}

\begin{center}
\begin{tabular}{llllllll}
 $n_a$ & $r_a$ & $n_b$ & $r_s$& $\lambda_{aa}$& $\lambda_{ba}$  & $\lambda_{ba}$  & ind.  \\
  \hline

  \\
  10000 & 0.01 & 250000 & 0.001 & 0.01 & 0.004 & 0.1  & paBv251 \\
  100000 & 0.001 & 500000 & 0.0001 & 0.01 & 0.02 & 0.1 & paBv511 \\
  100000 & 0.001 & 1000000 & 0.0001 & 0.01 & 0.01 & 0.1 & paBv1011
\end{tabular}
\captionof{table}{Simulation parameters}
\label{tab:simpars}
\end{center}

\bibliographystyle{plain}

\def\cprime{$'$} \def\cprime{$'$}
  \def\polhk#1{\setbox0=\hbox{#1}{\ooalign{\hidewidth
  \lower1.5ex\hbox{`}\hidewidth\crcr\unhbox0}}}

\end{document}